\documentclass[journal,twoside,web]{IEEEmwc}
\usepackage{cite}
\usepackage{amsmath,amssymb,amsfonts}
\usepackage{graphicx}
\usepackage[mathlines,switch]{lineno}
\usepackage{multicol,multirow}
\usepackage{marginnote}
\usepackage{stfloats}
\usepackage{needspace}

\usepackage{booktabs}
\usepackage{tabularx}

\usepackage{makecell}
\usepackage{mcomstd}

\usepackage{hyperref}
\hypersetup{colorlinks,
      linkcolor=nblue,
      citecolor=nblue,
      urlcolor=nblue,
      filecolor=nblue,
      pdftitle={Where Conversations Wait: Return-Aware KV Cache Placement for LLM Serving in LEO Networks},
      pdfauthor={Shuyang Li, Qiang Wu, Ran Wang, Jie Hao, Hao Liu, Hongke Zhang, Jiawen Kang}}

\usepackage{etoolbox}

\makeatletter
\patchcmd{\biographynophoto}
  {\vskip 4\baselineskip plus 1fil minus 0\baselineskip}
  {\vskip 0.6\baselineskip}
  {}{\PackageWarningNoLine{IEEE-WCM}{Biography spacing patch failed}}
\makeatother

\title{Where Conversations Wait: \\ Return-Aware KV Cache Placement \\ for LLM Serving in LEO Networks}

\author{Shuyang~Li, Qiang~Wu, Ran~Wang, Jie~Hao, Hao~Liu, Hongke~Zhang, and Jiawen~Kang}

\pubid{\begin{tabular}{@{}p{30pc}@{}}\\[-2pt]\multicolumn{1}{c}{}\\[7pt]\end{tabular}}

\newlength{\mwcfootwd}
\AtBeginDocument{\settowidth{\mwcfootwd}{\fontsize{7}{9}\selectfont IEEE Wireless Communications Magazine • Month~Year}}

\begin{document}

\maketitle

\funding{This work was supported in part by the National Science and Technology Major Project under Grant 2026ZD1307100, in part by the Zhejiang Provincial Pioneer Program under Grant 2026SDXT011, in part by the Major Scientific and Technological Special Project of Jiangsu Province under Grant BG2025003, and in part by the Frontier Technologies Research and Development Program of Jiangsu under Grant BF2024067.}

\begin{firstfootnote}
Shuyang Li, Ran Wang, Jie Hao, and Hao Liu are with the College of Computer Science and Technology, Nanjing University of Aeronautics and Astronautics, Nanjing, China.
Ran Wang is also with the College of Computer and Data Science, Fuzhou University, Fuzhou, China.
Qiang Wu is with the College of Computer Science and Technology, Zhejiang University, Hangzhou, China.
Hongke Zhang is with the School of Electronic and Information Engineering, Beijing Jiaotong University, Beijing, China.
Jiawen Kang is with the School of Automation, Guangdong University of Technology, Guangzhou, China.
\textit{(Corresponding authors: Qiang Wu; Ran Wang.)}

This work has been submitted to the IEEE for possible publication. Copyright may be transferred without notice, after which this version may no longer be accessible.
\end{firstfootnote}

\bodyfont

\begin{abstract}
With limited ground gateway connectivity, low Earth orbit satellites could run large language models for users beyond terrestrial coverage.
In multi-turn conversations, follow-ups can reuse the key--value (KV) cache from earlier turns.
After a satellite handover, a follow-up may reach one satellite while its cache remains on another.
Migrating the cache at every handover moves it repeatedly and crowds it onto a few satellites, where eviction forces recomputation.
Fetching it on follow-up arrival adds the transfer to the time to first token (TTFT).
We propose Return-Aware State Placement (RASP), which decides when and where to move the idle cache.
At turn end, RASP estimates the return time from observed pauses and maps it to a future access window.
It then transfers the cache directly to the predicted access satellite, or to a one-hop neighbor when load forecasts indicate that satellite will be busy.
In trace-driven simulations of a Starlink-like constellation under two access models, RASP transfers 58.0\% and 10.2\% less idle-cache data than per-handover migration and raises service-level objective (SLO) attainment from 85.08\% and 85.84\% to 99.15\% and 99.08\%.
Relaying output from the original satellite attains similar SLO rates without moving the cache, but uses more GPU time and has a higher median follow-up TTFT.
Fetching on arrival attains 97.46\% and 97.03\%; against it, RASP lowers median follow-up TTFT but raises P75--P95 TTFT and idle-cache traffic.
\end{abstract}

\section{Introduction}
Low Earth orbit (LEO) satellites in non-terrestrial networks can extend connectivity beyond terrestrial coverage.
If a ground gateway is reachable and link capacity is sufficient, a terrestrial data center can receive user requests via satellite, perform large language model (LLM) inference, and return the results.
Where connectivity to a ground gateway is limited, satellites with onboard computing could serve LLM requests within the constellation \cite{xing2024cots,sandholm2026skymemory}.
An onboard serving instance maintains a key--value (KV) cache in graphics processing unit (GPU) memory. The cache stores the attention keys and values of processed tokens for reuse during token-by-token decoding \cite{kwon2023pagedattention}.
Retaining the cache lets follow-ups reuse computational results from earlier turns.
For Llama-3-8B, an FP16 KV cache occupies 128~KiB per context token. A 1,000-token context thus requires about 131~MB of GPU memory for the cache \cite{filippova2026stochastickv}.

\begin{figure*}[!t]
\noindent
\makebox[\textwidth][l]{%
\ifodd\getpagerefnumber{fig:scenario}
\hspace*{\dimexpr\textwidth-180mm\relax}%
\fi
\includegraphics[width=180mm]{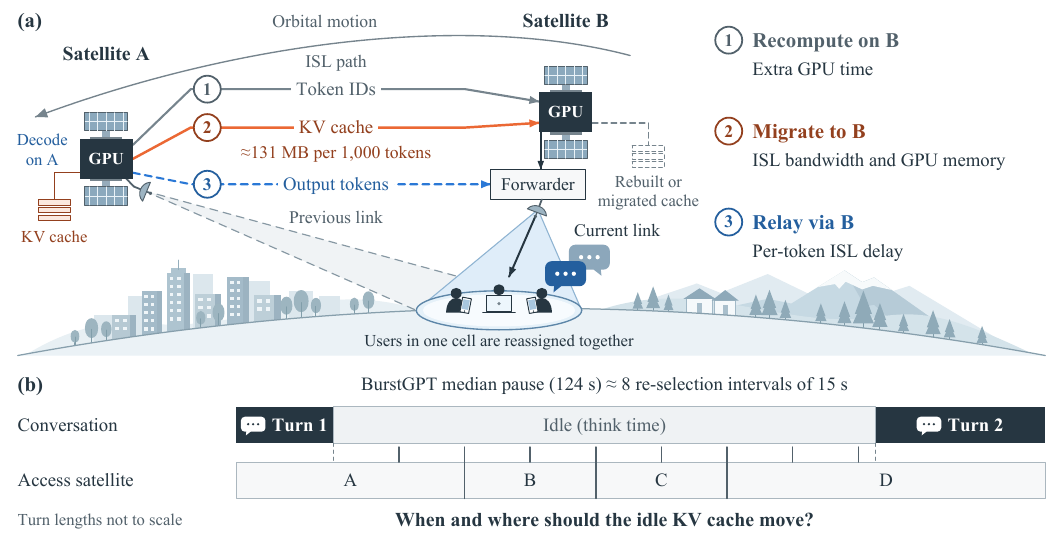}%
}
\caption{(a) KV cache handling at a handover during decoding. (b) Access re-selections (ticks) and handovers during the idle pause.}
\label{fig:scenario}
\end{figure*}

In LEO, orbital motion can change the user's access satellite between turns. After such a \emph{handover}, a follow-up may arrive via one satellite while another holds its cache.
At 550~km altitude, a satellite may remain visible from a given location for only a few minutes. Starlink measurements indicate a 15~s scheduling interval \cite{tanveer2023making}.
We study two access rules that differ in how often handovers occur. Under \emph{periodic re-selection}, each service cell re-selects its satellite every 15~s, matching the measured interval. Under \emph{sticky handover}, each cell retains its satellite while the satellite remains visible, avoiding handovers until coverage ends.
The BurstGPT trace of a real LLM service \cite{wang2025burstgpt} shows a median inter-turn pause of 124~s, or about 8 intervals of 15~s under periodic re-selection (Fig.~\ref{fig:scenario}).
Only 8.9\% of pauses last 15~s or less.
In one diagnostic run under periodic re-selection, at least one handover occurs during the pause preceding 71\% of follow-ups.

At a handover during decoding, the new access satellite can rebuild or receive the cache. Alternatively, the original satellite can continue decoding and relay the output (Fig.~\ref{fig:scenario}).
Between turns, migrating the cache at every handover (\emph{per-handover migration}) can transfer the same idle cache over inter-satellite links (ISLs) several times before a follow-up reuses it (Fig.~\ref{fig:framework}).
This policy can also concentrate idle caches on a few access satellites, where GPU memory pressure may trigger eviction.
After cache eviction, a follow-up requires reprocessing the full conversation history during \emph{prefill}.
In our serving model, ready prefill batches take priority over decode batches and may delay token delivery for other requests on the same GPU.

Keeping the cache on its host avoids idle transfers, but the next request and its response may then cross several ISL hops, adding latency to every turn.
If a follow-up requires a remote cache transfer, the transfer adds to the time to first token (TTFT), measured from request submission to first-token delivery.
With placement during the pause, the transfer may finish before the follow-up arrives.
An inaccurate return-time estimate can trigger a transfer even when the follow-up could reuse the cache locally.
Should the idle cache move, and if so, when? Which satellite should hold it for the next request?

Table~\ref{tab:related_work} compares representative work on state migration and placement; return awareness means using a signal or an estimate of next-turn arrival to guide idle-cache placement.
Llumnix \cite{sun2024llumnix}, Lee \textit{et al.} \cite{lee2026ctho}, Pallas \cite{ding2026pallas}, and EdgeFlow \cite{zhang2026edgeflow} migrate decoding requests by copying the cache, recomputing it, or both, and Komet \cite{pfandzelter2024komet} plans the migration of general application state along orbital trajectories.
For idle conversations, SYMPHONY \cite{agarwal2026symphony} prefetches an offloaded cache on a client typing hint, and SkyMemory \cite{sandholm2026skymemory} moves prompt-prefix KV chunks just before satellites leave view.

Two properties of LEO serving make earlier placement possible.
In both access models, orbital geometry and the satellite selection rules determine future access windows, and the server can directly observe when a turn ends, so it can trigger placement without waiting for a client hint.
We study how to map a follow-up's estimated arrival time to a future access window and select a satellite to hold the full conversation KV cache and serve the follow-up.

\begin{table*}[t]
\centering
\caption{Comparison of representative work on serving-state migration and placement.}
\label{tab:related_work}
\setlength{\tabcolsep}{2.5pt}
\renewcommand{\arraystretch}{1.10}
\begin{tabularx}{\textwidth}{@{}l*{6}{>{\centering\arraybackslash}X}@{}}
\toprule
\makecell[c]{\textbf{Work}} &
\makecell[c]{\textbf{LLM}\\\textbf{KV-Cache}\\\textbf{State}} &
\makecell[c]{\textbf{Decoding-}\\\textbf{Request}\\\textbf{Migration}} &
\makecell[c]{\textbf{Idle-State}\\\textbf{Placement}} &
\makecell[c]{\textbf{Moving}\\\textbf{Serving}\\\textbf{Nodes}} &
\makecell[c]{\textbf{Proactive}\\\textbf{State}\\\textbf{Movement}} &
\makecell[c]{\textbf{Return}\\\textbf{Awareness}} \\
\midrule
Llumnix \cite{sun2024llumnix} & \checkmark & \checkmark & & & & \\ \addlinespace[1.5pt]
Lee \textit{et al.} \cite{lee2026ctho} & \checkmark & \checkmark & & & & \\ \addlinespace[1.5pt]
Pallas \cite{ding2026pallas} & \checkmark & \checkmark & & & \checkmark & \\ \addlinespace[1.5pt]
EdgeFlow \cite{zhang2026edgeflow} & \checkmark & \checkmark & & & & \\ \addlinespace[1.5pt]
SYMPHONY \cite{agarwal2026symphony} & \checkmark & & \checkmark & & \checkmark & \checkmark \\ \addlinespace[1.5pt]
Komet \cite{pfandzelter2024komet} & & & & \checkmark & \checkmark & \\ \addlinespace[1.5pt]
SkyMemory \cite{sandholm2026skymemory} & \checkmark & & \checkmark & \checkmark & \checkmark & \\ \addlinespace[1.5pt]
\midrule
\textbf{RASP (ours)} & \checkmark & \checkmark & \checkmark & \checkmark & \checkmark & \checkmark \\
\bottomrule
\end{tabularx}
\par\vspace{3pt}
\end{table*}

In this paper, we propose Return-Aware State Placement (RASP). Our main contributions are as follows.
\begin{itemize}[\setlength{\leftmargin}{1em}\setlength{\labelwidth}{0.6em}\setlength{\labelsep}{0.4em}]
\item \textbf{Return-aware placement:} At turn end, RASP estimates the follow-up's arrival time from observed inter-turn pauses and identifies the expected access satellite. If the cache must move, RASP attempts a direct transfer, skipping intermediate cache placements (Fig.~\ref{fig:framework}).
\item \textbf{Load-aware overflow:} RASP uses load forecasts to select that satellite or an eligible one-hop neighbor. Serving a follow-up on a neighbor shifts its prefill away from the expected access satellite, where prefill could delay ongoing decoding.
\item \textbf{Trace-driven evaluation:} We compare eight policies, including RASP variants, under both access models. RASP transfers 58.0\% and 10.2\% less idle-cache data than per-handover migration. We also quantify its latency, GPU-time, and traffic costs.
\end{itemize}

\section{Return-Aware State Placement}

\subsection{Conversation State and Its Three Phases}
An LLM first \emph{prefills} the input to build the KV cache and then \emph{decodes} one token per step, reusing and extending the cache.
Prefill contributes to TTFT, whereas the time between tokens (TBT) reflects how regularly users receive tokens.
Our serving model prioritizes ready prefill batches over decode batches, potentially delaying decoding on the same GPU.
Between turns, the cache is \emph{idle}.
If the next turn reuses it, only the new input requires prefill; if it has been evicted, the full history must be reprocessed.

\subsection{Predicting the Next Access Satellite}
The access timeline lists each cell's access satellites and handover times. In both access models, operators can compute this timeline minutes ahead using the ephemeris and the access selection rule.
At turn end, RASP predicts the return time by adding the median duration of the last 512 completed pauses across conversations to the current turn's end time. Before observing a completed pause, it uses a default duration of 120~s.
RASP consults the cell's timeline to identify the expected access satellite at the predicted return.

\subsection{Choosing the Cache Destination}
The expected access satellite also serves new conversations. To distribute prefill load, RASP chooses either this satellite or a one-hop ISL neighbor as the cache destination.
It estimates each cell's first-turn arrival rate over the preceding 300~s. It then sums the rates by the satellite expected to serve each cell at the predicted return time.
For each candidate, it counts follow-ups assigned to that satellite and expected within a 10~s window centered on the current follow-up's predicted return. It adds one for the current follow-up and divides the total by 10~s. The resulting follow-up arrival rate is added to the candidate's first-turn rate.

A neighbor may reserve resources for demand in its own coverage area and lend only a share of its GPU time and KV memory.
It qualifies if it lends at least half its GPU time at the predicted return and at least half its KV memory at placement, and meets both requirements again 10~s after the predicted return.
For each neighbor, RASP divides the combined arrival rate by the smaller of its GPU time shares at the predicted return and 10~s later; the expected access satellite is counted at its full share.
RASP selects the expected access satellite if its forecast load is at or below the \emph{load threshold}. Otherwise, it selects the busiest eligible neighbor at or below the threshold to maintain large overflow batches.
If no eligible neighbor is at or below the threshold, RASP selects the least loaded of the expected access satellite and its eligible neighbors.

\begin{figure*}[!t]
\noindent
\makebox[\linewidth][l]{\includegraphics[width=180mm]{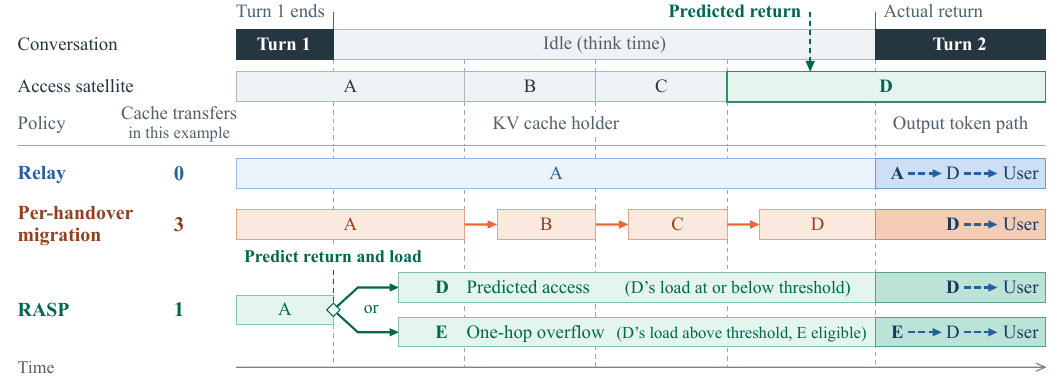}}
\caption{Idle KV cache placement across three handovers under three policies. Time is not to scale.}
\label{fig:framework}
\end{figure*}

\subsection{Moving the Idle Cache}
A cache already at its destination remains in place. Otherwise, the destination reserves memory, evicting the least recently used idle caches as needed. The current holder then sends the cache.
If admission fails, the host retains the cache, and RASP can retry the same destination at a later handover. At most one cache transfer succeeds during each idle period.
In Fig.~\ref{fig:framework}, RASP transfers the cache directly from A to either D or D's one-hop neighbor E, skipping B and C.

\subsection{Serving the Follow-Up}
If the cache is still in transit when the user returns, the remaining transfer time adds to TTFT.
If a retained cache is available at dispatch, RASP first routes the follow-up to its holder. The current access satellite forwards the input over ISLs if the holder is remote.
Without a cache at dispatch, the current access satellite prefills the full conversation history and new input.

If the selected overflow neighbor holds the cache upon follow-up arrival, it serves the entire turn even if the actual and predicted access satellites differ, so that the load moved by overflow is not migrated back. Later handovers update the token delivery path, which can span multiple ISL hops.
For requests not served by an overflow neighbor, RASP attempts Llumnix-style live migration~\cite{sun2024llumnix} if the decoder is remote either after generating the first token or after a handover during decoding.
Staged copying overlaps with decoding, but decoding pauses during the final copy. Tokens are relayed while the decoder remains remote.

\section{Performance Evaluation}

\begin{figure*}[!t]
\centering
\includegraphics[width=\textwidth]{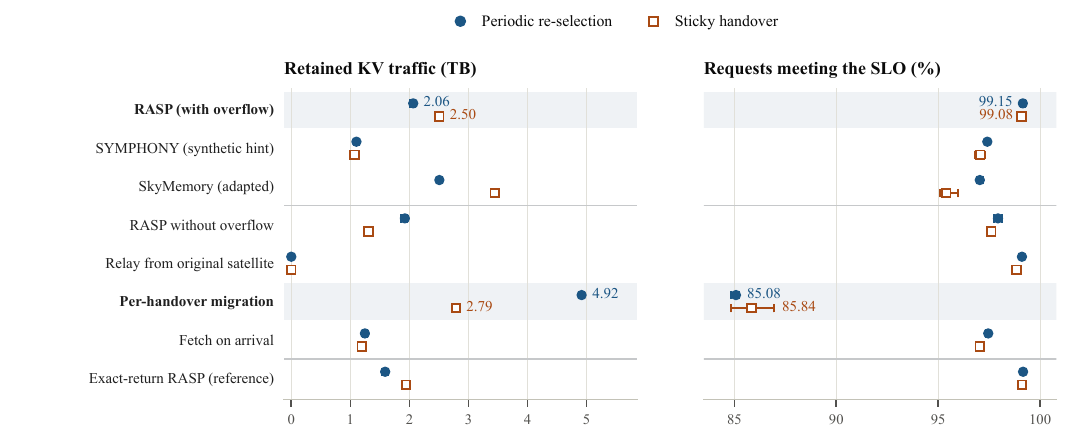}
\caption{Retained KV traffic and all-request SLO attainment for eight policies under both access models. Points show three-seed means, and whiskers show seed ranges.}
\label{fig:schemes}
\end{figure*}

\subsection{Simulation Setup}
Our trace-driven, flow-level simulator models Hypatia's first Starlink shell \cite{kassing2020hypatia} with 72 orbital planes of 22 satellites each at 550~km altitude and 53$^\circ$ inclination. Each satellite has four ISL neighbors, and each link operates at 100~Gbit/s.
We group users into 0.5$^\circ$ cells in a 10$^\circ$ by 10$^\circ$ region centered at 45$^\circ$N. Demand is uniform across the region.
In the baseline scenario, this region generates all demand, and satellites outside it lend their full GPU time and KV memory budgets.
Periodic re-selection picks the visible satellite with the highest elevation, reflecting the Starlink scheduler's preference \cite{tanveer2023making}.
Sticky handover retains a satellite until its elevation falls below 25$^\circ$.

Each simulated satellite runs Llama-3-8B on an 80~GiB A100 with about 59~GiB for KV caches.
We derive batch times from Vidur's A100 profiles \cite{agrawal2024vidur} and schedule ready prefill batches ahead of decode batches.
We resample conversations from BurstGPT \cite{wang2025burstgpt}, which contains 55,920 conversations averaging 4.2 turns each. We use the recorded turn counts, think times, first-turn input lengths, and per-turn output lengths.
For early follow-ups with intact history, we infer the new input token count by subtracting the previous reply length from the change in request length. For other follow-ups, we sample from these inferred input lengths.
The server retains the full conversation history and ends the conversation early if the context would exceed the model's 8,192-token limit.
We scale the arrival process from the Azure LLM inference trace \cite{patel2024splitwise} to set the regional rate of new conversations.
At base load, the regional rate equals one new conversation per second multiplied by the mean number of serving satellites (about 12 under periodic re-selection and 16 under sticky handover).
After a 300~s warm-up, approximately 30,000 and 38,000 requests arrive during the measurement window $[300,1380)$~s under periodic re-selection and sticky handover, respectively. When the window closes, no new conversations start, but ongoing conversations can continue for up to 120~s.

The base-load comparisons include adaptations of SYMPHONY~\cite{agarwal2026symphony} and SkyMemory~\cite{sandholm2026skymemory}, handover policies, \emph{fetching on arrival}, and an \emph{exact-return reference} that uses exact return times and the spatial distribution of first-turn demand.
The handover policies are \emph{relay}, \emph{recompute}, \emph{stop-and-copy}, which suspends decoding during the transfer, \emph{live migration} following Llumnix \cite{sun2024llumnix}, and \emph{Pallas} \cite{ding2026pallas} and \emph{EdgeFlow} \cite{zhang2026edgeflow}, implemented from their descriptions.
For Llama-3-8B, EdgeFlow selects full-cache transfer.
We extend the last four to idle conversations by forwarding their caches at every access change, and call the extended live migration \emph{per-handover migration}.
Of these, Fig.~\ref{fig:schemes} includes relay and per-handover migration; results for the others are given in the text.

The two idle-cache baselines have the same GPU memory budget and use Llumnix during decoding.
On receiving a synthetic typing hint, \emph{SYMPHONY hint}~\cite{agarwal2026symphony} attempts one cache prefetch to the current access satellite.
Each follow-up generates one hint 11.3~s before submission, matching the mean lead time in SYMPHONY's ShareGPT analysis. For shorter pauses, the hint occurs at turn end.
The trace contains no keystrokes, and this model produces no false hints.
At matched thresholds, the overflow variant applies RASP's rule to the access satellite at hint time and its eligible one-hop neighbors. The load forecasts refer to the instant 11.3~s after the hint.
\emph{SkyMemory}~\cite{sandholm2026skymemory} transfers the entire conversation cache when the host's elevation falls below the cell's 25$^\circ$ threshold. It selects the satellite that most recently came into view, preferably in the host's orbital plane.
At follow-up submission, the access satellite fetches the cache if needed.
Both adaptations retain entire caches in GPU memory and abstract away SYMPHONY's disaggregated storage and SkyMemory's shared prefix chunks.
Unless noted, RASP denotes the online policy with overflow at the default load threshold of 2 arrivals/s. We also test 3 arrivals/s and, in a separate ablation study, disable overflow.
The simulation aggregates per-cell arrival counts and observed pauses across the region, excluding data collection costs. All policies release a conversation's cache after its final recorded turn.

We average the base-load results across three paired seeds. For each seed, all policies use the same conversation inputs, constellation, and hardware. Follow-up submission times can vary across policies because pauses start at turn completion. Unless otherwise stated, sensitivity tests and labeled diagnostics use one seed.

A request meets the service-level objective (SLO) if it completes, its TTFT is at most 2~s, and its own 99th-percentile TBT is at most 100~ms.
We compute SLO attainment and GPU time per request (each request's share of batch time) across all arrivals in the measurement window.
P99 denotes the 99th percentile.
All requests included in Figs.~\ref{fig:schemes}--\ref{fig:lend} were completed.
Retained KV traffic is the idle-cache data transferred: the end-to-end payload (TB) of all successful idle-cache transfers initiated during the measurement window, including on-arrival fetches. We count each transfer once and exclude decode-time migration and relayed tokens.
Paired values correspond to periodic re-selection and sticky handover, respectively.

\subsection{Should an Idle Cache Follow Every Handover?}
\begin{figure*}[!t]
\centering
\includegraphics[width=\textwidth]{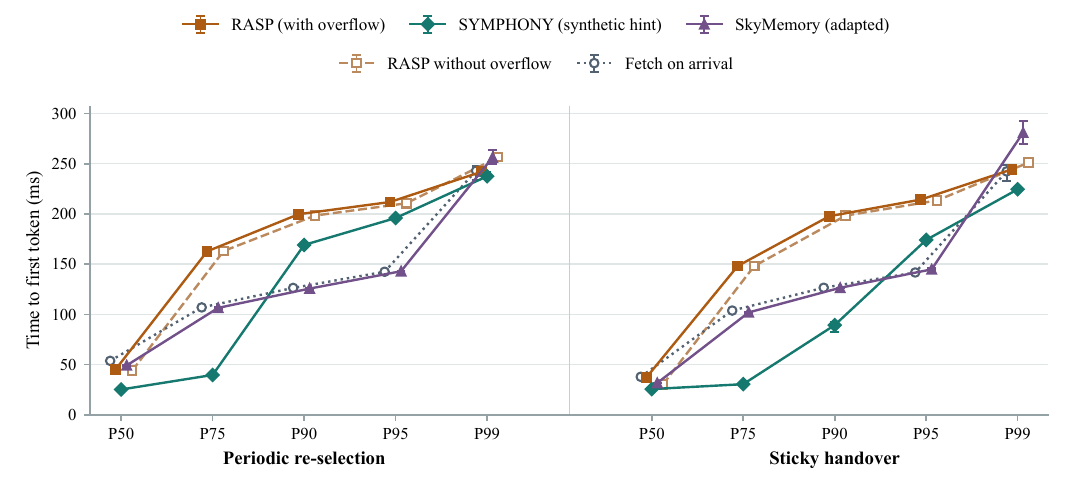}
\caption{Follow-up TTFT percentiles at base load. Points show three-seed means, and whiskers show seed ranges.}
\label{fig:budget}
\end{figure*}

\begin{figure*}[!t]
\centering
\includegraphics[width=\textwidth]{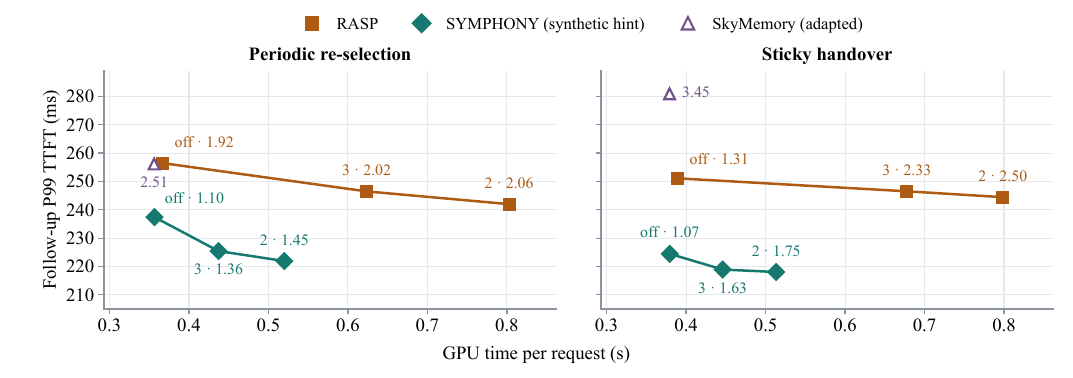}
\caption{Follow-up P99 TTFT versus GPU time per request at base load, averaged over three seeds. Labels give the load threshold (arrivals/s; off = no overflow) and retained KV traffic (TB per 1,080~s). SkyMemory labels give traffic only.}
\label{fig:lend}
\end{figure*}

In Fig.~\ref{fig:schemes}, per-handover migration transfers an average of 4.92 and 2.79~TB of idle-cache data and meets the SLO for 85.08\% and 85.84\% of requests.
In Figs.~\ref{fig:schemes}--\ref{fig:lend}, TBT violations account for nearly all SLO misses.
Memory pressure on the few satellites that accumulate idle caches triggers eviction, so only 79.6\% and 83.8\% of follow-ups reuse a retained cache; the rest require full-history prefill, which precedes decode batches.
For one diagnostic seed, 81.3\% and 68.5\% of delivered idle-cache bytes with known outcomes are transferred again or discarded before reuse.
In the same periodic re-selection run, handovers occur during decoding for 7.5\% of requests and during the preceding pause for 71\% of follow-ups. Thus, improving decode-time handovers alone has limited reach.
For the same seed, stop-and-copy, per-handover migration, Pallas, and EdgeFlow meet the SLO for 82\% to 86\% of requests, compared with 59.2\% and 67.1\% for recomputation.

RASP transfers 2.06 and 2.50~TB and meets the SLO for 99.15\% and 99.08\% of requests.
Relative to per-handover migration, mean paired traffic reductions are 58.0\% and 10.2\%. Including decode-time live migration lowers these reductions to 51.9\% and 3.8\%.
The exact-return reference transfers 1.59 and 1.94~TB of idle-cache data.
Attainment rates are 97.04\% and 95.39\% for SkyMemory and 97.41\% and 97.07\% for SYMPHONY hint.
Compared with RASP, fetching on arrival transfers less data (1.25 and 1.19~TB) and attains 97.46\% and 97.03\%.
SkyMemory, SYMPHONY hint, and fetching on arrival run without overflow. Without overflow, RASP attains 97.93\% and 97.60\%, retaining about 89--91\% of its SLO gain over per-handover migration.

Relaying transfers no idle-cache data and meets the SLO for 99.11\% and 98.84\% of requests.
Relaying uses 0.97 and 0.89 GPU seconds per request, compared with 0.80 and 0.80 for RASP. Median follow-up TTFT is 87 and 63~ms for relaying and 45 and 37~ms for RASP. ISLs carry 53.1\% and 45.4\% of output tokens under relaying, compared with 39.7\% and 40.7\% under RASP.
Thus, an idle cache should not follow every handover.
Relative to relaying, RASP trades retained KV traffic for lower GPU time and median follow-up TTFT at similar SLO attainment.

\subsection{When Should the Cache Move?}
Fig.~\ref{fig:budget} compares turn-end placement under RASP with fetching on arrival. Under periodic re-selection, the median is 44~ms for RASP without overflow and 54~ms for fetching on arrival. The corresponding P99 values are 256 and 243~ms.
At P75, P90, and P95, RASP with or without overflow incurs 56 to 73~ms more latency than fetching on arrival under periodic re-selection and 44 to 73~ms more under sticky handover.
Accordingly, 90.0\% and 90.6\% of completed follow-ups under RASP have a TTFT of at most 0.2~s, compared with 98.4\% and 98.5\% for fetching on arrival.
RASP with overflow correctly predicts the access satellite in 35.8\% and 57.5\% of cases. For SYMPHONY hint with overflow, the access satellite is the same at hint time and return in 79.0\% and 92.1\% of cases.
Under fetching on arrival, no handover occurs during the pause preceding 29\% and 49\% of follow-ups. Within each policy's no-change group, P75 is 27 and 29~ms for fetching on arrival and 169 and 55~ms for RASP without overflow.
When a handover occurs during the pause, the median falls from 92 and 101~ms with fetching on arrival to 42 and 43~ms with RASP without overflow. For the same groups, P75 rises from 115 and 121 to 160 and 166~ms. An incorrect access forecast can leave the cache on a remote satellite at submission and cause the follow-up to start there.

In a separate three-seed comparison without overflow, we vary transfer timing but keep the turn-end prediction rule for destination selection fixed. In both access models, waiting for the synthetic hint changes mean P50 and P99 by less than 1~ms each and saves 0.51 and 0.36~TB per window. Delaying the transfer until submission adds about 89~ms to P99 in both models.

Both adaptations yield lower P75, P90, and P95 TTFT values than RASP under both access models. SYMPHONY hint yields the lowest median.
RASP with overflow has a lower P99 than SkyMemory or RASP without overflow: P99 is 242, 237, and 256~ms for RASP, SYMPHONY hint, and SkyMemory under periodic re-selection and 244, 224, and 281~ms under sticky handover.
Thus, turn-end placement helps the typical follow-up but hurts those whose access satellite is mispredicted; a reliable hint keeps the median benefit with less traffic.

\subsection{What Does Shorter Tail Latency Cost?}
Under periodic re-selection (Fig.~\ref{fig:lend}), RASP with overflow, SYMPHONY hint without overflow, and SkyMemory use 0.803, 0.357, and 0.356 GPU seconds per request, respectively. The corresponding retained KV traffic is 2.06, 1.10, and 2.51~TB per window.
In both access models, RASP uses more GPU time than SkyMemory but achieves lower follow-up P99 TTFT with less retained KV traffic. Weighting transfers by route hop count yields higher totals for RASP (23.29 and 25.95~TB$\cdot$hop) than for SkyMemory (17.77 and 21.43~TB$\cdot$hop). SYMPHONY hint without overflow yields lower values than RASP for GPU time, follow-up P99, and retained KV traffic.
At the default threshold, diverting turn-end placements to neighboring satellites reduces follow-up P99 TTFT by 14.5 and 6.7~ms. Overflow adds 0.436 and 0.410 GPU seconds per request and 0.14 and 1.20~TB of retained KV traffic per window. Including decode-time live migration, which neighbor-served follow-ups avoid, changes the traffic differences to $-0.90$ and $+0.34$~TB.
For SYMPHONY hint, the same rule reduces tail latency by 15.5 and 6.4~ms at an additional cost of 0.163 and 0.134 GPU seconds per request.

For every seed and access model, default overflow raises SLO attainment by over one percentage point for both triggers.
Overflow moves follow-up prefill off the loaded access satellite, but spreading requests over more satellites can reduce batch sizes and raise GPU time per request.
At a threshold of 2 arrivals/s, RASP and SYMPHONY hint achieve similar all-request SLO attainment. Differences in TBT violations account for RASP's lead of +0.12 and +0.14 percentage points (seed ranges +0.05 to +0.18 and +0.10 to +0.18). Compared with SYMPHONY hint, RASP has a higher follow-up P99 TTFT, uses more GPU time (+0.283 and +0.285~s per request), and carries more retained KV traffic (+0.62 and +0.75~TB per window). Unlike the idealized SYMPHONY hint, RASP needs no client signal.

Across three paired seeds, raising the threshold from 2 to 3 arrivals/s reduces the mean share of RASP's full-run placement decisions that select a neighbor from 72.9\% to 46.4\% and from 73.1\% to 55.5\%.
For both triggers and access models, raising the threshold reduces overflow's extra GPU time and retained KV traffic but diminishes its P99 TTFT gains.
For RASP, all-request attainment changes by $-0.30$ and $-0.22$ percentage points, and GPU time changes by $-0.179$ and $-0.121$~s per request.

At twice the base load and a fixed threshold of 2 arrivals/s, results across three paired seeds still show similar SLO attainment (RASP vs.\ SYMPHONY hint, 98.13\% vs.\ 98.03\% and 97.55\% vs.\ 97.56\%). RASP's follow-up P99 exceeds that of SYMPHONY hint by 25.8 and 26.7~ms.
Thus, overflow shortens the tail and adds about one percentage point of SLO attainment, but roughly doubles RASP's GPU time per request.

\subsection{Sensitivity of the Exact-Return Reference}
The remaining experiments use exact return times, so they characterize placement and overflow without prediction error rather than the online predictor.
We vary load and resources to compare relaying and per-handover migration with two variants of the exact-return reference, one with overflow and one without (\emph{placement only}).
At a regional average of 0.3 new conversations per second per serving satellite, all four policies meet the SLO for at least 99.5\% of requests.
At twice the base load, attainment is 97.3\% and 95.8\% for relaying, 46.5\% and 40.1\% for per-handover migration, 78.1\% and 61.4\% for placement only, and 98.4\% and 97.9\% for the reference.
Under periodic re-selection with a TTFT limit of 0.2~s, all-request SLO attainment is 98.4\% for the reference, 96.5\% for placement only, and 91.6\% for relaying.

Relaying also uses resources from satellites outside the region. When these satellites lend one tenth of their GPU time and KV memory, relaying attains 85.3\% and 78.8\%, compared with 98.7\% and 98.4\% for the reference.

\subsection{Demand, Think Time, and Memory}
With 5 paired workload seeds, we evaluate the four policies in both the small region with uniform demand and a 20$^\circ$ by 40$^\circ$ region with population-weighted demand.
Across all 20 combinations of scenario, access model, and seed, placement only ranks between per-handover migration and relaying, 10.3 to 16.8 percentage points above per-handover migration.
In all 20 combinations, the reference matches relaying or exceeds it by up to 0.5 percentage points.
In the larger, population-weighted region, mean attainment across seeds is 79.4\% and 79.6\% for per-handover migration, 95.5\% and 90.4\% for placement only, 99.0\% and 98.6\% for relaying, and 99.1\% and 99.0\% for the reference.
Placement only evicts idle caches in every run under population-weighted demand in the larger region but never under uniform demand in the small region.

Multiplying all think times by 0.25 or 4 leaves the ranking of relaying, placement only, and per-handover migration unchanged.
Quadrupling the KV memory budget lifts per-handover migration to 96.5\% and 97.0\% in the small region, which placement only already reaches with the baseline budget.

\section{Open Challenges and Future Directions}
\textit{Return-time prediction.}
RASP's rolling median uses only pauses that end in an observed return, yet about one in ten BurstGPT pauses exceeds 39~minutes~\cite{wang2025burstgpt}.
A return-time model that also uses pauses still in progress could estimate the probability of a follow-up in each upcoming access window. With transfer times and typing-hint reliability, these probabilities could determine when to wait, when to move the cache, and where to hold it.

\textit{Global demand.}
In our baseline, all demand originates in the study region, and satellites elsewhere lend all their GPU time and KV memory.
Modeling demand by region and time of day could reveal how local traffic affects neighbors' spare capacity and when to adjust the overflow threshold.

\textit{Energy and thermal limits.}
Solar input, battery charge, and heat dissipation constrain satellite operation over an orbit~\cite{xing2024cots}.
Modeling the energy cost of GPU operations and link transfers could identify when to move caches and which satellites have the charge and thermal headroom to serve follow-ups.

\textit{On-board hardware and partial state.}
Lower ISL rates prolong transfers, smaller KV budgets make idle caches harder to retain, and slower accelerators lengthen recomputation.
Transferring selected KV blocks, compressing the cache, or reusing prefixes cached at the destination~\cite{sandholm2026skymemory} can reduce transfer volume, at the cost of the time required to restore usable KV state.

\section{Conclusion}
Serving LLMs from LEO satellites could reach users beyond terrestrial coverage, but the access satellite may change several times while a conversation waits.
This article asked whether the idle KV cache should move during that wait, and if so, when and where.
Our trace-driven simulations suggest three answers.
First, the cache should not follow every handover: migrating at every handover moves it repeatedly and causes evictions, whereas RASP moved 58.0\% and 10.2\% less idle-cache data and raised SLO attainment from 85--86\% to about 99\%.
Second, moving the cache once, at turn end, shortens the typical follow-up's wait, but a mispredicted access satellite lengthens it, so the benefit depends on how well return times can be predicted.
Third, placing it on a less loaded neighbor shortens the tail at the cost of GPU time, while relaying remains a strong alternative when satellites outside the served region have capacity to spare.
RASP needs no client hint, and sharper return-time models could extend its benefit.

\section*{Acknowledgment}
The authors used Claude (Anthropic) and Codex (OpenAI) to improve grammar, clarity, and readability. They verified the revisions and take full responsibility for the final content.

\section{References}
\bibliographystyle{IEEEtran}
\bibliography{reference}

\section{Biographies}
\begin{biographynophoto}{Shuyang Li}
[M] received the Ph.D. degree from Nanjing University of Aeronautics and Astronautics, China, in 2026.
\end{biographynophoto}
\begin{biographynophoto}{Qiang Wu}
[M] is currently a Professor at Zhejiang University, China.
\end{biographynophoto}
\begin{biographynophoto}{Ran Wang}
[SM] is currently a Professor at Nanjing University of Aeronautics and Astronautics, China, and is also affiliated with Fuzhou University, China.
\end{biographynophoto}
\begin{biographynophoto}{Jie Hao}
[M] is currently an Associate Professor at Nanjing University of Aeronautics and Astronautics, China.
\end{biographynophoto}
\begin{biographynophoto}{Hao Liu}
[M] is currently with Nanjing University of Aeronautics and Astronautics, China.
\end{biographynophoto}
\begin{biographynophoto}{Hongke Zhang}
[F] is currently a Professor at Beijing Jiaotong University, China.
\end{biographynophoto}
\begin{biographynophoto}{Jiawen Kang}
[SM] is currently a Professor at Guangdong University of Technology, China.
\end{biographynophoto}

\end{document}